\documentclass[aps,pra,reprint,superscriptaddress,longbibliography,amsmath,amssymb,floatfix]{revtex4-2}
\usepackage[T1]{fontenc}
\usepackage{lmodern}
\usepackage[utf8]{inputenc}
\usepackage{microtype}
\usepackage{bm,graphicx,booktabs,array}
\usepackage[colorlinks=true,linkcolor=blue,citecolor=blue,urlcolor=blue]{hyperref}
\hypersetup{pdftitle={Spatial modes and the effect of angular filtering on noise in nondegenerate parametric down-conversion},pdfsubject={Frequency-selective spatial quantum noise in pulsed twin beams},pdfkeywords={parametric down-conversion, spatial correlations, photon-number noise, longitudinal ordering}}
\newcommand{\dd}{\mathrm{d}}
\newcommand{\ii}{\mathrm{i}}

\newcommand{\avg}[1]{\left\langle #1\right\rangle}
\newcommand{\sinc}{\operatorname{sinc}}
\newcommand{\Tz}{\mathcal{T}_z}
\begin{document}
\title{Spatial modes and the effect of angular filtering on noise in nondegenerate parametric down-conversion}
\author{Yifan Yang}
\affiliation{College of Chemistry and Materials Science, Northwest University, Xi'an 710069, China}
\email{yyf23@stumail.nwu.edu.cn} 

\date{\today}
\begin{abstract}
Bright twin beams can exhibit strong photon bunching in each beam and sub-shot-noise fluctuations in their photon-number difference. The correlations between beams enable precision measurements and quantum imaging, while the fluctuations within a beam can enhance nonlinear light--matter interactions. How does collecting only part of the emission affect these two properties of a quantum light source? We calculate the spatial coherence and photon statistics of two nondegenerate frequency bands produced by pulsed type-I parametric down-conversion. In a high-gain model with one transverse dimension, angular filtering reduces the effective number of signal spatial modes from 5.51 to 1.47. The signal autocorrelation $g_s^{(2)}$ increases from 1.18 to 1.67, even as the noise reduction factor of the photon-number difference falls from 0.883 to 0.796. A first-order Magnus approximation matched to the same signal brightness before filtering also predicts stronger bunching, yet predicts an increase in the noise reduction factor from 0.675 to 0.771. Comparing the noise with and without the filters thus tests whether a source model captures the spatial correlations available to a measurement.
\end{abstract}
\maketitle

\section{Introduction}
Quantum light sources allow the fluctuations of light to be tailored to a measurement. In precision interferometry, squeezing the field quadrature sampled by the interferometer can reduce the noise in a phase measurement~\cite{Caves1981,Xiao1987,Grangier1987}. This principle has extended the sensitivity of gravitational-wave detectors~\cite{LIGO2011,Tse2019}. In beam tracking and microscopy, the spatial overlap of the detected field with the mode carrying the signal determines how much of the available noise reduction can be used~\cite{Treps2002,Treps2003,Taylor2013,Casacio2021}.

Twin-beam imaging gives a particularly direct example. A weakly absorbing object removes a small number of photons from the probe beam. Fluctuations in the incident photon number can obscure this loss in a single image. If a second beam carries a spatially resolved record of those fluctuations, a reference pixel can supply an estimate of the illumination at the corresponding probe pixel. Subtracting the two counts can then reveal weak absorption below the shot-noise limit~\cite{Jedrkiewicz2004,Brida2009,Brida2010,Samantaray2017}. The choice of which pixels to pair is part of the measurement. Collecting more light in a reference pixel can introduce fluctuations uncorrelated with those at the probe pixel.

Large fluctuations can themselves be useful when quantum light drives a nonlinear response. Bright squeezed vacuum generated by high-gain parametric down-conversion (PDC) provides a striking example. Its rapid photon-number fluctuations can enhance optical harmonic generation~\cite{Spasibko2017}. Experiments on atomic tunneling ionization have demonstrated the influence of the driving-field statistics on the photoelectron spectrum~\cite{Jiang2026}. In xenon, measurements resolving individual pulses show that rare, intense pulses contribute disproportionately to the high-energy photoelectron yield~\cite{Liu2026}. These experiments motivate a complementary question about the source. What intensity fluctuations reach the interaction region after the beam has been spectrally filtered and spatially selected?

The connection between these applications is especially clear for an ideal two-mode squeezed vacuum. The number of pairs produced in a pulse fluctuates. Each arm separately has thermal photon statistics, with $g^{(2)}=2$. Yet every pair contributes exactly one photon to each arm, so the photon-number difference vanishes for perfect collection. In a pulsed bulk crystal, the partners are distributed over a range of frequencies and emission directions. An aperture can pass one photon while excluding its partner. It can also improve noise cancellation by rejecting light whose partners already lie outside the other detector's acceptance. The outcome depends on where the correlations reside in the emitted field.

Several different mode decompositions enter this problem. In the weak-gain limit, the Schmidt modes of a photon pair describe its spectral and spatial entanglement~\cite{Law2000,Law2004}. Pump shaping and phase matching can tailor these modes~\cite{Grice2001,Mosley2008} and control the number of modes amplified in pulsed sources~\cite{Wasilewski2006,Eckstein2011}. Mode-selective detection plays a central role in optical frequency combs and multimode quantum networks~\cite{Brecht2015,Pinel2012,Roslund2014,Pysher2011,Chen2014}. With finite spectral filters, a measurement of the signal alone also includes photons whose partners fall outside the selected idler band~\cite{Christ2014}. A joint Schmidt decomposition~\cite{Pradhan2026}, the spatial coherence modes of one collected beam, and a mode count inferred from its intensity autocorrelation~\cite{Kopylov2026} can therefore give different descriptions of the same source.

For bright PDC, both the gain and the crystal geometry redistribute the light among spatial modes~\cite{Sharapova2015,Perez2014,Amooei2025}. The coupling of transverse momentum to frequency~\cite{Gatti2009,Brambilla2010} makes the measured spatial correlations sensitive to spectral filtering~\cite{Kuniyil2026}. Models of pulsed twin beams account for finite pump duration and beam size, diffraction, walk-off, and angle-dependent spectral coherence~\cite{Brambilla2004,Gatti2023}. Riabinin, Sharapova, and Meier studied the interplay of gain and spatial walk-off for frequency-degenerate emission~\cite{Riabinin2021}. For two different frequencies, even perfectly opposite transverse momenta correspond in general to unequal emission angles. This difference affects which detector regions collect correlated light.

At high gain the field generated in one part of the crystal seeds amplification farther along the propagation direction. The order of these interactions can affect the output modes~\cite{Christ2013,Quesada2014}, as illustrated by studies of dispersive propagation and spectral engineering in waveguides~\cite{Taheri2026,Kumar2026}. A practical question for source characterization is whether a model that reproduces the measured brightness can also predict how the noise changes when the collection angle is restricted.

Here we follow two nondegenerate frequency bands of a pulsed type-I PDC source from the crystal to a pair of detectors. We relate the signal autocorrelation to the spatial and spectral coherence of the collected light. We then ask how much of the signal noise can be canceled using the idler as a reference. To isolate the effect of longitudinal ordering, we compare the ordered evolution with the first Magnus exponential at matched signal brightness. In the high-gain example considered here, both models predict that the apertures select fewer spatial modes, but they predict opposite changes in the noise reduction factor. We give a two-setting test of this prediction and quantify how the choice of conjugate angles affects the collected covariance. For light--matter experiments these calculations characterize the incident field selected by the optics. Predicting the response of a target also requires modeling the field at the focus and its coupling to the material.

\section{Physical picture and experimental question}
\subsection{From a broad source to two collected bands}
\begin{figure*}[t]\centering
\includegraphics[width=\textwidth]{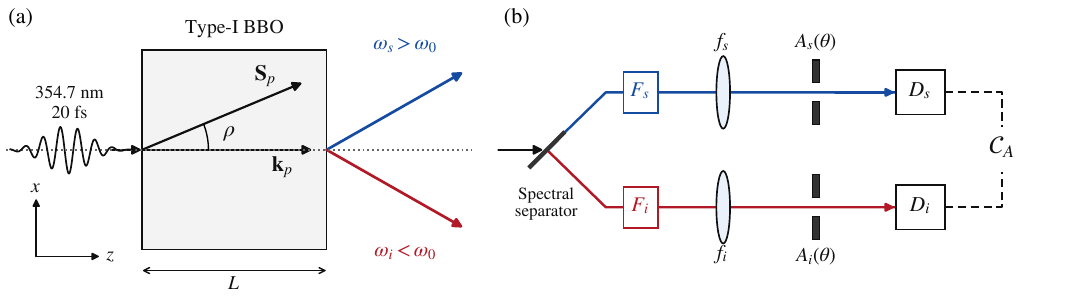}
\caption{Source and measurement schematic. (a) Spatial walk-off separates the pump energy-flow direction from its wavevector in type-I BBO. The outgoing colors denote two frequency bands of the same ordinary-polarized field. (b) After pump rejection, a spectral separator, filters \(F_s,F_i\), Fourier optics of effective focal lengths \(f_s,f_i\), and angular intensity acceptances \(A_s,A_i\) define the detected counts. The dashed connection denotes evaluation of their cross covariance \(\mathcal C_A\). Optical routing is schematic; pump rejection and collection optics are not part of the nonlinear propagation calculation.}
\label{fig:source}\end{figure*}

Figure~\ref{fig:source} separates the source from the measurement. An extraordinary pump drives one ordinary-polarized type-I field, with the degeneracy frequency defined by \(\omega_0=\omega_p/2\). In the birefringent crystal the pump energy-flow direction \(\mathbf S_p\) is tilted relative to its wavevector \(\mathbf k_p\); this spatial walk-off changes the overlap and amplification of the transverse modes. A short pump pulse also couples a range of frequency sums. The output therefore has a joint frequency--transverse-momentum structure, rather than two independently prescribed monochromatic beams.

Spectral transmission functions \(F_s,F_i\) define two nonoverlapping bands, and angular responses \(A_s,A_i\) define the regions collected by apertures or detector pixels. Filtering the output does not remove the undetected frequencies from the nonlinear interaction inside the crystal. The question addressed here is: for specified spectral bands and angular collection regions, which part of the amplified cross-band photon-number correlation reaches the detectors?

\subsection{Opposite momenta do not imply opposite angles}
\begin{figure*}[t]\centering
\includegraphics[width=\textwidth]{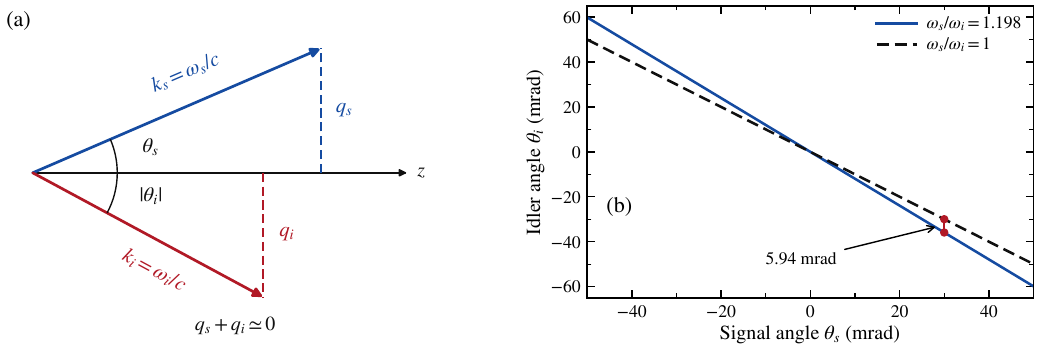}
\caption{Kinematic origin of unequal conjugate angles. (a) Air wavevectors of unequal magnitudes can have equal and opposite transverse components. (b) The degenerate mirror guide is compared with \(\sin\theta_i=-(1.09/0.91)\sin\theta_s\), using the centers of the chosen bands. At \(\theta_s=30\) mrad, the latter predicts \(\theta_i=-35.94\) mrad rather than \(-30\) mrad. These curves illustrate momentum-to-angle conversion; they are not fitted propagation results. The finite-band, finite-gain calculation is compared with this guide below.}
\label{fig:picture}\end{figure*}

For a pump with a narrow transverse angular spectrum, the dominant pairs have \(q_s+q_i\simeq0\). In air, \(q_a=(\omega_a/c)\sin\theta_a\) for \(a=s,i\). The same transverse momentum thus occupies a larger angle at the lower frequency, as illustrated in Fig.~\ref{fig:picture}. For nondegenerate bands, the angular correlation is stretched relative to the degenerate mirror relation \(\theta_i=-\theta_s\). This chromatic registration issue is relevant to collection of correlated image pixels~\cite{Samantaray2017}; the kinematic relation itself is established physics.

Finite pump width broadens the allowed momentum sum. Finite spectral acceptance combines several frequency-dependent angular mappings, while longitudinal phase matching, walk-off, and stimulated amplification determine their weights. The band-center momentum argument therefore supplies a useful initial alignment, but does not determine the complete covariance ridge or the best finite-aperture setting. Our calculation supplies these weights and the detected covariance at finite gain. It answers both where to look for a partner band and how much of the calculated correlation a specified collection geometry retains.

\section{Frequency-resolved type-I model}
\subsection{Fields, pump, and interaction kernel}
Let \(\xi=(q,\eta)\), where \(q\) is one transverse wavevector component and
\begin{equation}
 \omega=\omega_0(1+\eta),\qquad \omega_0=\omega_p/2.
\end{equation}
The ordinary-polarized field is normalized by
\begin{equation}
 [\hat a(\xi),\hat a^\dagger(\xi')]=\delta(q-q')\delta(\eta-\eta').
\end{equation}
Relative to normalization in \(\omega\), this definition absorbs a factor \(\sqrt{\omega_0}\) into the field. Both detected bands belong to this same field; independent signal and idler polarizations are not introduced.

For a classical undepleted pump, define
\begin{align}
 \alpha(W)&=\exp[-\tau^2(W-\omega_p)^2/2],\\
 \sigma&=\frac{W_x}{2\sqrt{\ln2}},\qquad
 \tau=\frac{T}{2\sqrt{\ln2}}.
\end{align}
where \(W_x\) and \(T\) are intensity full widths at half maximum. The continuous Gaussian pump amplitude has spatial and temporal factors \(\exp[-x^2/(2\sigma^2)]\) and \(\exp[-t^2/(2\tau^2)]\), respectively. We use \(W\), without subscript, exclusively for a sum frequency below.

For \(\xi=(q,\eta)\) and \(\xi'=(q',\eta')\), write
\begin{align}
 Q&=q+q',\qquad W=\omega+\omega',\\
 D&=\sqrt{k_p(W)^2-Q^2}-k_{oz}(q,\omega)-k_{oz}(q',\omega'),\\
 k_{oz}(q,\omega)&=\sqrt{k_o(\omega)^2-q^2},\qquad
 \Delta=D-Q\tan\rho .
\end{align}
Here \(k_o=n_o\omega/c\), and \(k_p(W)=n_{e,\mathrm{eff}}(W,\zeta)W/c\), with crystal cut angle \(\zeta\). The effective extraordinary index and the Sellmeier convention are specified in Appendix~\ref{app:material}. The symmetric coupling kernel is
\begin{align}
 \mathcal K(\xi,\xi';z)
 &=\frac{g}{L}\frac{\sigma\tau\omega_0}{2\pi}\alpha(W)\notag\\
 &\quad\times\exp\!\left[-\frac{\sigma^2}{2}
       (D\sin\rho+Q\cos\rho)^2\right]e^{\ii\Delta z} .
 \label{eq:kernel}
\end{align}
The factor \(\omega_0\) follows from changing the frequency integration variable to \(\eta\). Equation~\eqref{eq:kernel} defines the normalization of the dimensionless coupling \(g\). It is held fixed under changes of numerical grid; the kernel is not rescaled to a grid-dependent maximum singular value.

For a symmetric kernel the Hermitian generator of translations in $z$ in the interaction picture can be written as
\begin{align}
 \hat{\mathcal G}(z)&=\frac{\ii\hbar}{2}\big[\hat P^\dagger(z)-\hat P(z)\big],\\
 \hat P^\dagger(z)&=\int\dd\xi\,\dd\xi'\,\mathcal K(\xi,\xi';z)
 \hat a^\dagger(\xi)\hat a^\dagger(\xi').
\end{align}
The factor $1/2$ counts each unordered pair once. The two contractions in $(\ii/\hbar)[\hat{\mathcal G},\hat a]$ give equal terms, yielding
\begin{align}
 \partial_z\hat a(\xi,z)&=\int\dd\xi'\,\mathcal K(\xi,\xi';z)\hat a^\dagger(\xi',z),\\
 \partial_z\hat a^\dagger(\xi,z)&=\int\dd\xi'\,\mathcal K^*(\xi,\xi';z)\hat a(\xi',z).
 \label{eq:heis}
\end{align}
The fixed walk-off parameter \(\rho\), scalar effective pump index, frequency-independent phenomenological coupling prefactor, and one transverse dimension are model assumptions inherited or introduced in this extension. The calculation is exact in longitudinal ordering within this specified quadratic model, subject to the explicit numerical and pump-diffraction approximations below. It is not a full vector Maxwell simulation with frequency-dependent walk-off, nonlinear susceptibility, and mode-normalization prefactors.

\subsection{Canonical discretization and ordered propagation}
For positive quadrature weights \(w_j=\Delta q\,w_{\eta,j}\), use canonical modes \(\hat a_j=\sqrt{w_j}\hat a(\xi_j)\). The discrete matrix is
\begin{equation}
 K_{jk}(z)=\sqrt{w_jw_k}\,\mathcal K(\xi_j,\xi_k;z),\qquad K^T=K.
\end{equation}
In a transformed transverse coordinate, \(w_j\) additionally includes its coordinate Jacobian. With \(\bm b=(\bm a,\bm a^\dagger)^T\),
\begin{equation}
 \partial_z\bm b=\mathsf H(z)\bm b,\qquad
 \mathsf H(z)=\begin{pmatrix}0&K(z)\\K^*(z)&0\end{pmatrix}.
 \label{eq:block}
\end{equation}
The transfer matrix is \(\mathsf T(L,0)=\Tz\exp[\int_0^L\mathsf H(z)\dd z]\). Numerically integrating Eq.~\eqref{eq:block} preserves ordering without substituting an exponential of a longitudinally averaged kernel. The output has the form
\begin{equation}
 \bm a_{\mathrm{out}}=U\bm a_{\mathrm{in}}+V\bm a^\dagger_{\mathrm{in}},
 \quad UU^\dagger-VV^\dagger=I,\quad UV^T=VU^T.
 \label{eq:canonical}
\end{equation}

\subsection{What constitutes a single mode?}
A direction labels a plane-wave coordinate. A normalized wave packet $u$ defines the operator
\begin{equation}
 \hat A[u]=\int\dd q\,\dd\eta\,u^*(q,\eta)\hat a(q,\eta),
 \quad [\hat A[u],\hat A^\dagger[v]]=\langle u,v\rangle .
\end{equation}
Two orthogonal packets can overlap in angle at every frequency. Frequency degeneracy, collinearity and a common polarization therefore do not fix the number of occupied packets. Two disjoint frequency bands select orthogonal \emph{subspaces}, each of which can support many packets.

There is a second distinction between labeling the subsystems and counting squeezed degrees of freedom. For orthogonal modes $\hat a,\hat b$, the modes $\hat c_\pm=(\hat a\pm\hat b)/\sqrt{2}$ obey
\begin{equation}
 \hat a^\dagger\hat b^\dagger
   =\tfrac12[(\hat c_+^\dagger)^2-(\hat c_-^\dagger)^2].
\end{equation}
A two-mode squeezer thus becomes two single-mode squeezers with opposite squeezing phases in this basis. A passive change of basis preserves the number of nonzero squeezing parameters. For the full lossless map these parameters follow from the singular values $\sinh r_k$ of $V$ in Eq.~\eqref{eq:canonical}. A restricted set of output rows does not determine this full spectrum.

\subsection{Output bands and connected covariance}
For vacuum input, define
\begin{equation}
 n_j=\sum_k|V_{jk}|^2,\qquad
 N=V^*V^T,\qquad M=UV^T .
 \label{eq:moments}
\end{equation}
The \(N\) and \(M\) matrices are, respectively, the normal and anomalous field moments. Wick's theorem gives, for two nonoverlapping detector channels,
\begin{equation}
 C_{jk}=\avg{\Delta\hat n_j\Delta\hat n_k}=|M_{jk}|^2+|N_{jk}|^2.
 \label{eq:wick}
\end{equation}
The normal term is retained because the two channels are parts of one type-I field. The same-mode shot-noise delta term is absent between disjoint bands. Positivity of Eq.~\eqref{eq:wick} alone does not certify entanglement or sub-shot-noise detection.

The unit-transmission bands are
\begin{equation}
 B_s=[0.08,0.10],\qquad B_i=[-0.10,-0.08].
 \label{eq:bands}
\end{equation}
At \(\lambda_p=354.7\) nm they correspond to vacuum wavelength intervals 644.909--656.852 nm and 771.087--788.222 nm. The output filters \(F_s,F_i\) act only when observables are assembled. All frequencies in the larger computational window remain coupled during propagation. For a uniform physical \(q\) grid,
\begin{align}
 n_F(q_j)&=\frac{1}{\Delta q}\sum_\ell F_\ell n_{j\ell},\\
 C_{si}(q_j,q_k)&=\frac{1}{\Delta q^2}\sum_{\ell m}F_{s,\ell}F_{i,m}C_{j\ell,km}.
 \label{eq:detector}
\end{align}
The canonical counts and covariances already contain the frequency integration weights. They must not be multiplied by those weights a second time.

\subsection{An ordering control with the same low-gain amplitude}
Define the dimensionless integrated discrete kernel
\begin{equation}
 B=\int_0^L K(z)\,\dd z .
\end{equation}
For each matrix element of the specified kernel the integral is analytic: its longitudinal factor is \(e^{\ii\Delta L/2}\sinc(\Delta L/2)\). The first-Magnus transfer matrix is
\begin{equation}
 T_1=\exp\begin{pmatrix}0&B\\B^*&0\end{pmatrix}.
 \label{eq:magnusone}
\end{equation}
This is a canonical finite-gain transformation, not a Born truncation. If \(B=Z\,\operatorname{diag}(r_j)Z^T\) is its Takagi decomposition, its output modes remain \(Z\) as the coupling is varied, with occupations \(\sinh^2 r_j\). The low-gain pair amplitude is exactly the same as in the ordered calculation. The approximation is the longitudinally integrated first-Magnus construction discussed in Refs.~\cite{Quesada2014,Taheri2026}; applying it here is a controlled comparison rather than a new approximation.

The distinction arises because \([\mathsf H(z_1),\mathsf H(z_2)]\) generally does not vanish. Its upper diagonal block is \(K(z_1)K^*(z_2)-K(z_2)K^*(z_1)\), which mixes modes. Generation at one position changes the fields amplified at later positions, with frequency-dependent longitudinal phases and spatial overlap. Integrating the pair kernel before exponentiation omits this interleaved evolution. A nonzero difference between normalized spatial profiles at equal detected brightness cannot be removed by simply recalibrating the pump amplitude.

To see the operator content of this correction, let $z_1>z_2$, $K_j=K(z_j)$, and $P_{12}=K_1K_2^*-K_2K_1^*$. Then
\begin{equation}
 \Omega_2=\frac12\int_0^L\!\dd z_1\int_0^{z_1}\!\dd z_2
 \begin{pmatrix}P_{12}&0\\0&P_{12}^*\end{pmatrix},
 \quad P_{12}^\dagger=-P_{12}.
\end{equation}
This term generates a passive rotation. In the ordered Dyson series, odd products of $\mathsf H$ contribute to $V$ and even products to $U$. Thus the leading possible difference in $V$ at fixed small $g$ is of order $g^3$, and in $N$ it is of order $g^4$. A passive rotation alone leaves the vacuum invariant. Its interleaving with pair production and the higher odd orders can change the projections onto finite bands. The finite-gain comparison below retains all orders in the numerical evolution and does not assign the correction solely to $\Omega_2$.

\subsection{Photon counting with spectral and angular transmission}
Let \(p_{a,j}\in[0,1]\) denote the complete passive intensity transmission of canonical output mode \(j\) into channel \(a\). The channels have disjoint spectral support. Write \(n_j=N_{jj}\), and define the normally ordered excess covariance
\begin{equation}
 E_{jk}=|N_{jk}|^2+|M_{jk}|^2 .
\end{equation}
Gaussian moment factoring and independent vacuum loss ports give
\begin{align}
 \bar N_a&=\sum_j p_{a,j}n_j,\\
 V_a&=\operatorname{Var}\hat N_a
       =\bar N_a+\sum_{jk}p_{a,j}p_{a,k}E_{jk},\\
 \mathcal C_{si}&=\sum_{jk}p_{s,j}p_{i,k}E_{jk}.
 \label{eq:noisecontractions}
\end{align}
The shot term is \(\bar N_a\). Replacing it by \(\sum_jp_{a,j}^2 n_j\) would describe deterministic weighting of ideal counts and would omit the binomial noise of a physical filter.

We use the equal-electronic-weight noise reduction factor
\begin{equation}
 \sigma_N=\frac{V_s+V_i-2\mathcal C_{si}}{\bar N_s+\bar N_i}.
 \label{eq:nrf}
\end{equation}
The denominator is the variance of independent coherent beams with the same detected means. Thus \(\sigma_N<1\) is a sub-shot-noise intensity-difference criterion within the stated detection model. For an electronic weight \(\beta\), the corresponding denominator is \(\bar N_s+\beta^2\bar N_i\). The minimum normalized noise is the smaller generalized eigenvalue of the covariance matrix with off-diagonal elements \(-\mathcal C_{si}\), relative to \(\operatorname{diag}(\bar N_s,\bar N_i)\). This optimization is different from minimizing the unnormalized subtraction variance.

\subsection{Spatial coherence modes of the collected light}
For one arm let $D_a=\operatorname{diag}(\sqrt{p_{a,j}})$, with real nonnegative transmission amplitudes in a specified reference plane. The unused ports contain vacuum. The normalized one-particle coherence operator and the transmitted pair moment are
\begin{equation}
 \Gamma_a=\frac{D_a N^T D_a}{\bar N_a},\qquad
 M_a=D_a M D_a,\quad \bar N_a>0 .
\end{equation}
The transpose follows from $N_{jk}=\avg{\hat a_j^\dagger\hat a_k}$. We take partial traces in the physical $q\otimes\eta$ discretization, including the canonical quadrature weights exactly once:
\begin{align}
 (\Gamma_q)_{jk}&=\sum_\ell(\Gamma_a)_{j\ell,k\ell},&
 (\Gamma_\eta)_{\ell m}&=\sum_j(\Gamma_a)_{j\ell,jm}.
\end{align}
The transverse coherence modes satisfy $\Gamma_q u_k=w_k u_k$ with $\sum_k w_k=1$. In the continuum $\Gamma_q(q,q')$ acts by integration over $q'$. Mode intensities can overlap even when $\int u_j^*(q)u_k(q)\dd q=\delta_{jk}$. On the uniform grid the plotted density is $|u_{k,j}|^2/\Delta q$ for Euclidean-normalized eigenvectors.

Define participation numbers by
\begin{equation}
 K_X=\frac{1}{\operatorname{Tr}\Gamma_X^2},
 \quad X=q,\eta,q\eta,\qquad \Gamma_{q\eta}=\Gamma_a .
 \label{eq:modal}
\end{equation}
$K_q=1$ means that the collected first-order coherence occupies a single transverse mode. It imposes no requirement of a single spectral mode or a pure many-photon state. Factorization $\Gamma_a=\Gamma_q\otimes\Gamma_\eta$ implies $K_{q\eta}=K_qK_\eta$. We do not assume factorization. These quantities depend on the collected band and the chosen separation of coordinates. In particular, tracing frequency at fixed $q$ differs from tracing it at fixed external angle.

Using Eq.~\eqref{eq:noisecontractions}, the bucket autocorrelation is
\begin{align}
 g_a^{(2)}&=1+\frac{V_a-\bar N_a}{\bar N_a^2}
          =1+\frac{1+\chi_a}{K_{q\eta}},\label{eq:g2}\\
 \chi_a&=\frac{\|M_a\|_F^2}{\|D_a N^T D_a\|_F^2}.
\end{align}
An isolated thermal marginal of independent squeezed pairs has $M_a=0$. If one instead collects losslessly a complete set of independent single-mode squeezed vacua, $\|M_a\|_F^2=\sum_k n_k(n_k+1)$ in their eigenbasis, giving $g_a^{(2)}=1+2/K_{q\eta}+1/\bar N_a$. A spectral filter alone does not guarantee either limit. Even when $\chi_a$ is negligible, inferring $K_q$ from $g_a^{(2)}$ requires knowledge of the spectral content.

\subsection{Coincidence selection and Schmidt modes}
The distinction between a single-arm measurement and a coincidence selection exists even at arbitrarily low gain. Let $P_s,P_i$ select rows in the two passbands, with no angular masks. In the one-pair sector the amplitude for one photon in each band is $J=P_s B P_i^T$. Its singular-value decomposition reads
\begin{equation}
 \frac{J}{\|J\|_F}=\sum_k\sqrt{\lambda_k}\,u_k v_k^T,
 \qquad K_{\rm pair}=\frac{1}{\sum_k\lambda_k^2}.
\end{equation}
Here $v_k$ is the conjugate of the usual right singular vector. Both sets of packets contain frequency and transverse momentum. The signal density operator conditioned on this event is $\Gamma_{s|i}=JJ^\dagger/\|J\|_F^2$. For single-arm counting let $L_s=P_s B$ and $L_o=L_s(I-P_i^T P_i)$. The two orthogonal partner subspaces give $L_sL_s^\dagger=JJ^\dagger+L_oL_o^\dagger$. Hence, to leading order in gain,
\begin{align}
 \Gamma_s&=f\,\Gamma_{s|i}+(1-f)\Gamma_{s|o},\\
 f&=\frac{\|J\|_F^2}{\|L_s\|_F^2},\quad
 \Gamma_{s|o}=\frac{L_oL_o^\dagger}{\|L_o\|_F^2}.
\end{align}
A zero-weight term is omitted. The measured ratio $\mathcal C_{si}/\bar N_s$ tends to $f$ in the low-gain limit with ideal detection. It counts partners in the selected idler band per signal photon. The two density operators can therefore have different purities. At high gain the full propagated moments replace this one-pair construction.

\subsection{An aperture test with two settings}
Use a full angular reference within the same spectral bands and then insert paired Gaussian intensity masks,
\begin{equation}
 A_b(\theta)=\exp[-(\theta-\mu_b)^2/(2a^2)],\quad b=s,i .
 \label{eq:acceptance}
\end{equation}
Here $a$ is the rms angular width. Define
\begin{align}
 \Delta\sigma_N(a)&=\sigma_N(a)-\sigma_N(\infty),\label{eq:contrast}\\
 R(a)&=\frac{1-\sigma_N(a)}{1-\sigma_N(\infty)} .
\end{align}
The reference includes all calculated angles and uses the same collection optics with the masks removed. For $\sigma_N(\infty)<1$, a negative contrast or $R>1$ means a larger fractional noise reduction. The change in detected flux precludes an inference about sensitivity at fixed dose. The difference remains well defined even when the reference is at shot noise.

Write $X_b=V_b-\bar N_b$ and $\bar N_\Sigma=\bar N_s+\bar N_i$. Completing a square gives
\begin{align}
 1-\sigma_N&=H-B_{\rm im},\label{eq:budget}\\
 H&=\frac{2(\mathcal C_{si}-\sqrt{X_sX_i})}{\bar N_\Sigma},&
 B_{\rm im}&=\frac{(\sqrt{X_s}-\sqrt{X_i})^2}{\bar N_\Sigma}.
\end{align}
$H$ measures how far the covariance exceeds the geometric mean of the excess variances, in shot-noise units. $B_{\rm im}$ penalizes unequal excess fluctuations. Both terms can change under angular selection. The masks improve noise reduction precisely when the increase in $H$ exceeds the increase in $B_{\rm im}$.

\section{Computational method}
\subsection{Selected-output-row propagation}
Only rows of \(U,V\) required by Eq.~\eqref{eq:detector} need be stored. Let \(P\) select those rows in the doubled mode space and set \(R(z)=P\mathsf T(L,z)\). The propagator composition law implies
\begin{equation}
 \partial_z R=-R\mathsf H(z),\qquad R(L)=P.
\end{equation}
For \(s=(L-z)/L\) and \(\mathsf W=R^T\),
\begin{equation}
 \partial_s\mathsf W=L\mathsf H[L(1-s)]^T\mathsf W .
 \label{eq:backward}
\end{equation}
This is an exact row-selection identity for the discretized evolution. It removes unused \emph{output} rows, while every retained row still evolves over the complete input and intermediate mode space. Independent row blocks are integrated with DOP853. Global contractions in Eq.~\eqref{eq:moments} are formed after assembling all selected rows, including correlations between different blocks. Small-grid comparisons with independently propagated full forward transfer matrices test this construction.

\subsection{Rotated-coordinate accelerator}
The 100-\(\mu\mathrm{m}\) reference uses the unexpanded kernel~\eqref{eq:kernel}, with a sparse amplitude cutoff of \(10^{-13}\). For the larger 500-\(\mu\mathrm{m}\) calculation we introduce
\begin{align}
 p&=q\cos\rho-[k_{oz}(q,\omega)-k_r(\omega)]\sin\rho,\\
 k_r(\omega)&=\tfrac12 k_p(\omega_p)+k_p'(\omega_p)(\omega-\omega_0).
 \label{eq:p}
\end{align}
Let \(b=p-k_r\sin\rho\) and \(t=(k_o^2-b^2)^{1/2}\). On the forward branch,
\begin{align}
 q&=b\cos\rho+t\sin\rho,\quad k_{oz}=-b\sin\rho+t\cos\rho,\\
 J&=\frac{\dd q}{\dd p}=\frac{k_{oz}}{t}>0 .
 \label{eq:jacobian}
\end{align}
The transformation is exact; canonical quadrature supplies \(\sqrt{J_jJ_k}\) in the kernel. The acceleration additionally expands the longitudinal pump diffraction correction
\begin{equation}
 r=\sqrt{k_p(W)^2-Q^2}-k_p(W)
   =-\frac{Q^2}{2k_p(W)}+O(Q^4).
\end{equation}
The production result retains the zeroth-order term, and an independent calculation retains the \(Q^2\) correction. Appendix~\ref{app:rotation} gives the expansion and separates this approximation from the exact coordinate change.

After the single-particle phases are factored out, the uniform-background coupling is a two-dimensional Hankel kernel in \(p\) and \(\eta\). Its action is evaluated by zero-padded linear convolutions. Irregular Gauss--Legendre nodes inside the detector intervals are coupled through separate exact sums; they are not interpolated onto the background frequency grid. Spatial interpolation is used only when output observables are mapped to common physical coordinates.

\subsection{External angles and convergence criteria}
For a plane interface, transverse wavevector conservation gives the external vacuum relation
\begin{equation}
 q=\frac{\omega}{c}\sin\theta,\qquad
 J_\theta(\omega,\theta)=\frac{\dd q}{\dd\theta}=\frac{\omega}{c}\cos\theta.
 \label{eq:air}
\end{equation}
Each frequency is mapped separately. A spatial density is multiplied by \(J_\theta\), and a two-arm covariance by the product of the two corresponding Jacobians, before frequency integration. In the rotated calculation the canonical density is first divided by \(\Delta p\,J\), or its two-arm counterpart, to recover a physical \(q\)-density. Cubic splines map the result to a common \(q\) or \(\theta\) grid; values outside the computed support are set to zero and small negative interpolation artifacts are clipped.

We prescribe relative changes below 1\% for integrated occupations, physical spatial-density \(L^2\) norms, and normalized angular-profile \(L^2\) norms. The spatial covariance tolerance is 3\% in the relative \(L^2\) norm. Absolute canonical residuals must be below \(10^{-5}\). Tests independently refine or enlarge the transverse grid, transverse window, background frequency grid, and frequency window; tighten the ODE tolerances; increase the detector quadrature order; and, for the rotated calculation, increase the pump-diffraction expansion order. Each norm compares the refined result on the common physical domain, with the baseline norm in the denominator. These are finite-resolution acceptance criteria for the specified detected observables, not rigorous error bounds for an unfiltered continuum spectrum.

\section{Numerical results}
\subsection{Reference configurations}
Table~\ref{tab:parameters} specifies two configurations. Both have a 20-fs pump intensity duration, \(\rho=0.067\) rad, and a collinear phase-matching cut \(\zeta=0.5761988885\) rad, set using the 650-nm signal wavelength and its energy-conjugate partner 780.748 nm. These phase-matching reference wavelengths differ slightly from the centers of the finite detector bands in Eq.~\eqref{eq:bands}. The frequency window is initially \(-0.25\leq\eta\leq0.25\) and is independently enlarged to \(\pm0.33\). Only forward-propagating modes within the implemented Sellmeier range are used.

\begin{table}[tb]
\centering\small
\caption{Production configurations for profiles. The ordered noise comparison in A uses tighter relative and absolute tolerances of $2\times10^{-8}$ and $2\times10^{-10}$ and a maximum step of 1 in the normalized propagation coordinate. The background frequency count precedes replacement of detector-band cells by Gauss nodes; the actual count is used in the mode dimension (background / actual). \(\Delta q\) applies to A and \(\Delta p\) to B.}
\label{tab:parameters}
\setlength{\tabcolsep}{4pt}
\begin{tabular}{lcc}\toprule
Parameter & A & B\\\midrule
Crystal length \(L\) (\(\mu\mathrm{m}\)) & 100 & 500\\
Pump width \(W_x\) (\(\mu\mathrm{m}\)) & 20 & 70\\
Transverse nodes & 61 & 145\\
Grid spacing (\(\mu\mathrm{m}^{-1}\)) & 0.05 & \(1.94/145\)\\
Frequency spacing \(\Delta\eta\) & 0.01 & 0.005\\
Frequency nodes & 50 / 50 & 100 / 98\\
Gauss nodes per band & 2 & 3\\
Input modes / rows & 3050 / 244 & 14210 / 870\\
ODE tolerances & \(2\times10^{-7}/2\times10^{-9}\) & same\\
Maximum ODE step & 0.04 & 1\\
Pump diffraction & full & \(Q^0\)\\\bottomrule
\end{tabular}
\end{table}

\subsection{A low-gain comparison of mode counts}
For configuration A, decomposing the projected pair amplitude gives $f=0.371$ and $K_{\rm pair}=7.51$. Counting the signal band without conditioning gives $K_{q\eta}=8.59$ in the same limit. Most signal photons have a partner outside the chosen idler band. Under the five separate grid, window and quadrature tests the ranges are $0.3698$--$0.3712$, $7.50$--$7.59$ and $8.57$--$8.68$, respectively, rounded outward. The difference between the two mode counts persists. The values describe the joint frequency and transverse coordinates of each arm, before the partial trace over frequency.

\subsection{Gain-dependent occupations and angular profiles}
\begin{figure*}[tb]\centering
\includegraphics[width=\textwidth]{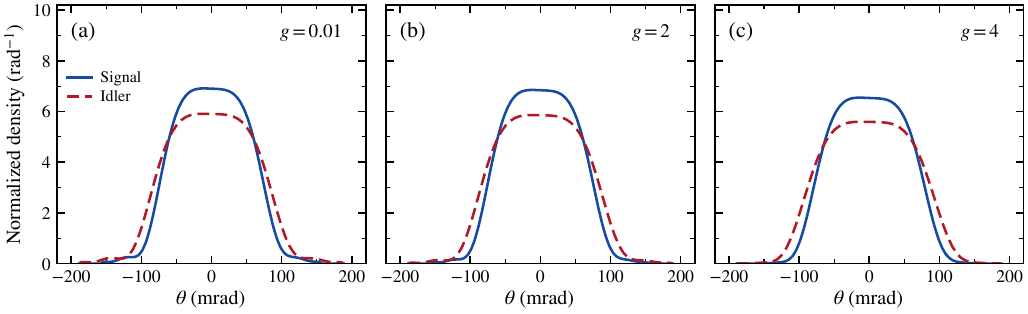}
\caption{Normalized external angular densities for configuration A. Solid blue and dashed red curves are the signal and idler detector bands, respectively. Each profile is divided by its own integrated occupation, so this figure describes angular shape rather than amplification.}
\label{fig:thin}\end{figure*}

For configuration A, Table~\ref{tab:gain} lists the calculated occupations and angular standard deviations. The signal-band widths are smaller than the idler-band widths throughout this gain range. The widths change only modestly and are slightly nonmonotonic across the three sampled couplings; the data do not support a general monotonic broadening law. Figure~\ref{fig:thin} displays the normalized profiles.

\begin{table}[tb]\centering\small
\caption{Configuration A: detector-band occupations and external-angle standard deviations. These are dimensionless occupations in the specified one-transverse-dimensional normalization, without an absolute pump-power or photon-flux calibration.}
\label{tab:gain}
\setlength{\tabcolsep}{3.2pt}
\begin{tabular}{rrrrr}\toprule
\(g\) & \(N_s\) & \(N_i\) & \(\sigma_{\theta,s}\) (mrad) & \(\sigma_{\theta,i}\) (mrad)\\\midrule
0.01 & \(6.867\times10^{-5}\) & \(7.045\times10^{-5}\) & 47.861 & 56.076\\
2 & 4.36730 & 4.47461 & 47.617 & 55.720\\
4 & 70.2287 & 71.5856 & 49.006 & 57.329\\\bottomrule
\end{tabular}\end{table}

\begin{figure}[tb]\centering
\includegraphics[width=\linewidth]{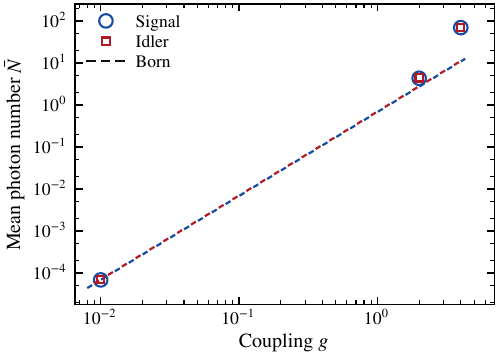}
\caption{Configuration A: occupations from ordered propagation (symbols) and first-order predictions (dashed curves). The symbols show the three couplings of Table~\ref{tab:gain}. The continuous curves are Born predictions, not fits or interpolated high-gain simulation curves.}
\label{fig:gain}\end{figure}

A direct first-order benchmark uses the \emph{same} kernel normalization and quadrature as the production calculation. If \(\mathcal K\propto g e^{\ii\Delta z}/L\), the first-order pair amplitude is proportional to
\begin{equation}
 V^{(1)}_{jk}=g A_{jk}\,e^{\ii\Delta_{jk}L/2}
          \sinc(\Delta_{jk}L/2),\qquad \sinc x=\frac{\sin x}{x},
 \label{eq:born}
\end{equation}
where \(A\) includes the Gaussian envelopes and canonical weights. Direct evaluation gives
\begin{equation}
 N_s^{(1)}=0.6866659\,g^2,\qquad N_i^{(1)}=0.7044848\,g^2 .
\end{equation}
At \(g=4\), the ordered result divided by this first-order prediction is 6.3922 for the signal and 6.3509 for the idler. Figure~\ref{fig:gain} shows the measured numerical points and the analytic quadratic reference. The enhancement establishes the importance of higher orders in gain for these occupations; it does not isolate the effect of longitudinal ordering from all other stimulated-emission effects. The following comparison supplies the nonperturbative control needed to isolate ordering effects.

\subsection{Ordering changes the collected spatial noise at fixed geometry}
We now hold all physical parameters of A fixed and compare ordered propagation with Eq.~\eqref{eq:magnusone}. Both calculations retain the entire intermediate frequency window and apply the same output bands. The first-Magnus exponential is evaluated by sparse matrix-exponential actions; no fitted modes or low-rank cutoff are introduced. The new ordered noise calculations use relative/absolute ODE tolerances \(2\times10^{-8}/2\times10^{-10}\), and reproduce the earlier baseline signal occupation to a relative difference of \(1.4\times10^{-8}\).

For a spatial covariance \(C(q_s,q_i)\), normalize its integral to unity and call the resulting map \(\widetilde C\). We quantify the shape difference as
\begin{equation}
 \epsilon_C=\frac{\|\widetilde C_1-\widetilde C_{\rm ord}\|_2}
                  {\|\widetilde C_{\rm ord}\|_2}.
 \label{eq:shapeerror}
\end{equation}
At \(g=0.01,2,4\), the differences are \(1.62\times10^{-6}\), 0.0869, and 0.3573, respectively. The weak-gain agreement provides a physical limit check; the increasing discrepancy is a gain-dependent redistribution, not merely a change in the total occupation.

\begin{figure*}[tbp]\centering
\includegraphics[width=.98\textwidth]{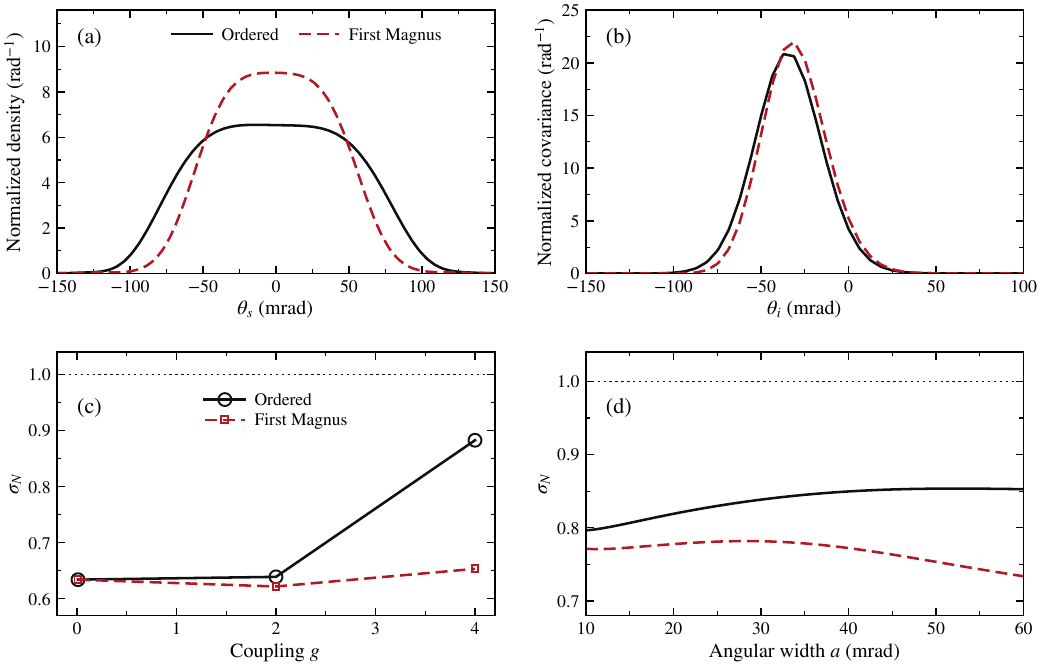}
\caption{Ordering and detected noise in configuration A. (a) Normalized signal angular density for ordered \(g=4\) and first-Magnus propagation matched to its signal occupation. (b) Idler covariance profile after a Gaussian signal angular transmission centered at 30 mrad with width 10 mrad, normalized to unit integral. (c) Equal-weight intensity-difference noise at the three common couplings; connecting lines guide the eye. (d) Noise under Gaussian angular transmission in both arms, at fixed centers given in the text. Panels (a,b,d) compare equal pre-aperture signal brightness; (c) compares equal coupling. The dotted line marks independent-coherent-state shot noise. Passive-transmission shot terms and auto covariances are retained in every noise evaluation.}
\label{fig:orderingnoise}\end{figure*}

Because the coupling has no experimental power calibration, comparing only at equal \(g\) leaves a possible brightness-calibration ambiguity. We therefore adjust the approximate model to \(g_1=4.234631\), matching the ordered \(g=4\) signal occupation \(\bar N_s=70.2287\) to a relative difference of \(6.6\times10^{-7}\). This fixes one scalar brightness, not both band occupations or the spatial distribution. The normalized signal-density and covariance differences remain 33.0\% and 36.5\%, respectively. Figure~\ref{fig:orderingnoise}(a,b) shows the resulting differences in the angular profile and collected reference correlation.

\begin{table*}[tb]\centering\small
\caption{Configuration A, fixed narrow spectral bands and all calculated output angles. The last row matches the ordered \(g=4\) signal brightness by varying the approximate-model coupling. \(\sigma_N\) uses equal electronic weights; \(\sigma_{N,\min}\) minimizes the coherent-reference-normalized noise over the electronic weight.}
\label{tab:noise}
\begin{tabular}{lrrrrr}\toprule
Model & \(g\) & \(\bar N_s\) & \(\bar N_i\) & \(\sigma_N\) & \(\sigma_{N,\min}\)\\\midrule
Ordered & 0.01 & \(6.86674\times10^{-5}\) & \(7.04493\times10^{-5}\) & 0.633944 & 0.633914\\
First Magnus & 0.01 & \(6.86672\times10^{-5}\) & \(7.04491\times10^{-5}\) & 0.633944 & 0.633914\\
Ordered & 2 & 4.367299 & 4.474606 & 0.638942 & 0.638615\\
First Magnus & 2 & 4.009826 & 4.113341 & 0.621733 & 0.621386\\
Ordered & 4 & 70.228670 & 71.585562 & 0.882742 & 0.877302\\
First Magnus & 4 & 51.948572 & 53.269131 & 0.653224 & 0.645062\\
First Magnus, matched & 4.234631 & 70.228624 & 72.010842 & 0.674645 & 0.662881\\\bottomrule
\end{tabular}\end{table*}

Table~\ref{tab:noise} gives the corresponding photon-counting observable. At equal signal brightness, the approximation predicts a depth below shot noise \(1-\sigma_N=0.3254\), whereas the ordered result gives 0.1173. The ratio is 2.77. Allowing the electronic weight to minimize its own coherent-reference-normalized noise gives 0.6629 and 0.8773, respectively, so a scalar electronic rebalance does not remove the discrepancy. This result concerns an ideal source-side intensity-difference measurement, not an absorption sensitivity, an entanglement dimension, or a quantum Fisher information.

In configuration A we center the signal mask at $\mu_s=30$ mrad and the idler mask at $\mu_i=-\arcsin[(1.09/0.91)\sin\mu_s]\simeq-35.936$ mrad. At $a=10$ mrad the two predicted noise factors, 0.7963 and 0.7713, appear close [Fig.~\ref{fig:orderingnoise}(d)]. Their changes from the respective full-angle baselines, however, have opposite signs. We examine this effect below.

As a controlled change of the detector rather than the source, we double each spectral interval to \(B_s=[0.07,0.11]\) and \(B_i=[-0.11,-0.07]\), keeping their centers, pump, crystal, and respective source couplings fixed. The ordered signal mean is then 140.2348. Using the same approximate-model calibration \(g_1=4.234631\) established for the narrower bands gives 140.2212, agreeing in mean count to 0.010\%. Nevertheless, the noise factors are 0.8147 and 0.4807. Thus a source calibration that also predicts the broader-band brightness accurately can still substantially overestimate its collected noise cancellation. This is a comparison of two spectral acceptances, not a universal bandwidth optimum or a complete gain--bandwidth phase diagram. For the broader bands, increasing the detector rule from four to six nodes changes \(\sigma_N\) by \(9.2\times10^{-7}\) in the ordered model and \(6.9\times10^{-6}\) in the equal-\(g=4\) first-Magnus model; the recalibrated broader-band approximate point is not separately refined.

At equal $g=4$, the maximum absolute changes in the full-angle $\sigma_N$ under separate transverse-grid, background-frequency and detector-quadrature refinements are 0.001884 (ordered) and 0.000768 (first Magnus). The normalized covariance shape difference stays between 0.3573 and 0.3578. In the comparison at matched brightness we fix $g_1$ at its baseline calibration throughout the refinement tests. This avoids compensating for changes of numerical resolution with a new fit.

\subsection{Spatial modes and the sign of the noise response}
\begin{figure*}[tb]\centering
\includegraphics[width=.97\textwidth]{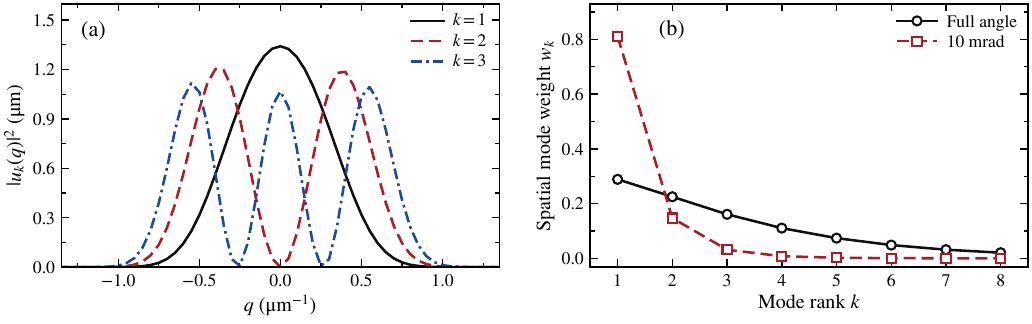}
\caption{Transverse modes of the signal band in configuration A, ordered propagation at $g=4$. (a) The first three normalized eigenmodes of $\Gamma_q$ before angular filtering. The intensities overlap although the complex amplitudes are orthogonal. (b) The first eight eigenvalues after tracing over frequency. Each spectrum is normalized by the total signal count in its own setting. The mask changes the eigenfunctions as well as the weights.}
\label{fig:modes}\end{figure*}

Figure~\ref{fig:modes} shows the leading spatial coherence modes of the signal band. Their intensities overlap in transverse momentum. A direction-resolving detector samples a sum of these contributions. For example, on the canonical grid $n_s(q_j)\Delta q=\bar N_s\sum_k w_k|u_{k,j}|^2$ before angular filtering. The off-diagonal coherence is needed to recover the functions $u_k$.

\begin{table*}[tb]\centering\small
\caption{Mode content and count statistics in A. $K_q$, $K_\eta$, $K_{q\eta}$, and $g_s^{(2)}$ refer to the signal alone. $H$, $B_{\rm im}$ and $\sigma_N$ involve both arms. Each mask has intensity width 10 mrad. The two gain parameters are fixed by matching the signal before inserting the masks.}
\label{tab:modes}
\begin{tabular}{llrrrrrrrrr}\toprule
Model & Setting & $\bar N_s$ & $\bar N_i$ & $K_q$ & $K_\eta$ & $K_{q\eta}$ & $g_s^{(2)}$ & $H$ & $B_{\rm im}$ & $\sigma_N$\\\midrule
Ordered & Full &70.229&71.586&5.512&1.023&5.630&1.178&0.1227&0.0055&0.8827\\
Ordered & Masks &11.167&9.814&1.470&1.023&1.502&1.666&0.2335&0.0298&0.7963\\
First Magnus & Full &70.229&72.011&4.204&1.024&4.290&1.233&0.3372&0.0118&0.6746\\
First Magnus & Masks &13.942&12.358&1.425&1.022&1.455&1.688&0.2627&0.0339&0.7713\\\bottomrule
\end{tabular}\end{table*}

The ordered signal is close to one spectral coherence mode ($K_\eta=1.023$) while $K_q=5.512$ over the full angular range (Table~\ref{tab:modes}). Inserting the masks raises the leading spatial weight from 0.289 to 0.811 and reduces $K_q$ to 1.470. For these narrow bands, in either propagation model, $\chi_s<0.0005$ for both settings. Here a single-arm intensity correlation therefore probes $K_{q\eta}$ closely. It is insufficient to predict the change in two-arm noise.

At $a=10$ mrad, Eq.~\eqref{eq:contrast} yields
\begin{align}
 \Delta\sigma_N^{\rm ord}&=-0.08641,& R_{\rm ord}&=1.737,\\
 \Delta\sigma_N^{(1)}&=+0.09661,& R_1&=0.703 .
 \label{eq:sign}
\end{align}
Both filtered beams remain below the shot-noise reference. In both models the imbalance penalty grows by about 0.02. The crucial difference is in $H$. In the ordered calculation it rises by 0.1108, exceeding the extra penalty of 0.0244. In the approximation it falls by 0.0745 while the penalty rises by 0.0221. In particular, the raw ordered covariance drops from 911.16 to 78.26. Its excess above the geometric mean of the auto fluctuations \emph{per detected photon} grows. This accounts for the reversal without attributing it to an increase in the number of transmitted pairs.

As a separate check, minimizing the normalized noise over the electronic weight in each setting changes the ordered result from 0.8773 to 0.7661 and the approximate result from 0.6629 to 0.7369. The signs survive this rebalancing. At equal $g=4$, without brightness matching, the first-Magnus contrast is also positive ($+0.1003$). In the weak-gain test at $g=0.01$ both models give $+0.1164$. For ordered propagation the contrast is $+0.1009$ at $g=2$. Two further ordered calculations give $+0.00626$ at $g=3.50$ and $-0.03314$ at $g=3.75$. Continuity of the finite-grid solution implies at least one zero between the latter two couplings. This bracket is specific to the baseline discretization. It does not establish a unique threshold or calibrate a pump energy.

\begin{figure*}[tb]\centering
\includegraphics[width=.98\textwidth]{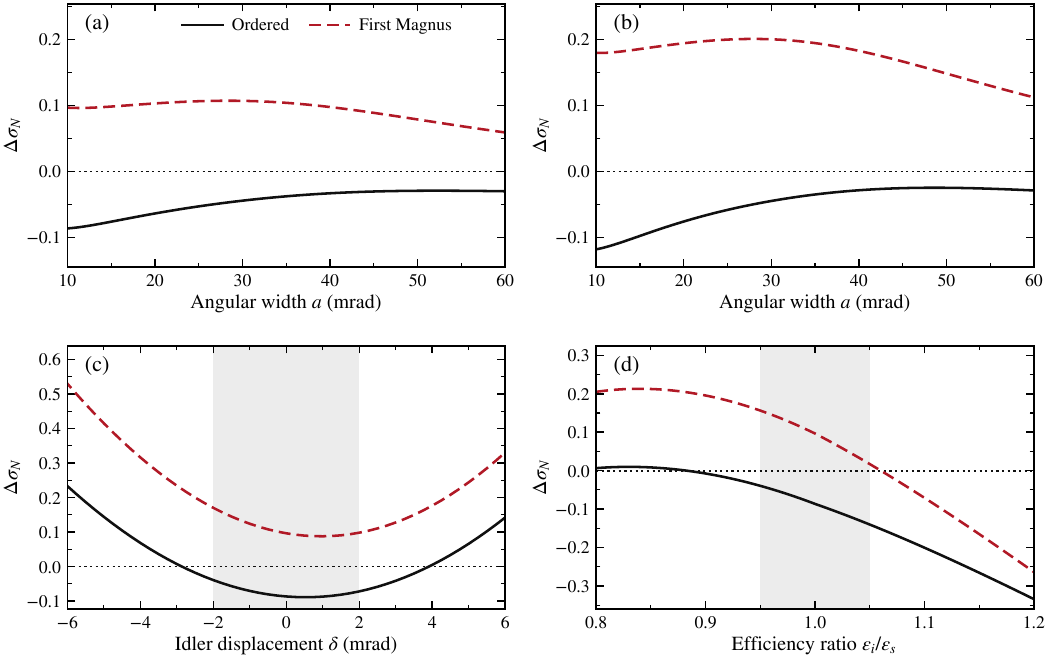}
\caption{Change in noise reduction factor upon inserting both angular masks in configuration A. Negative values mean improved fractional noise reduction. (a) Baseline spectral bands. (b) Twice the bandwidth with the same gain calibration. (c) At $a=10$ mrad the idler center moves by $\delta$ relative to its nominal angle. (d) At nominal alignment the larger arm efficiency is set to unity and the ratio is varied in both the reference and masked measurements. The black solid curve denotes ordered propagation and the red dashed curve denotes the first Magnus approximation. Shading marks separate scans over $\pm2$ mrad and $\pm5\%$ in efficiency ratio. Panels (c,d) use the narrow bands.}
\label{fig:contrast}\end{figure*}

\subsection{Bandwidth, alignment and detection loss}
We evaluated 201 widths from 10 to 60 mrad in steps of 0.25 mrad. At nominal alignment the two signs in Eq.~\eqref{eq:sign} persist at every sampled width, both for the original bands and for their doubled widths [Fig.~\ref{fig:contrast}(a,b)]. At $a=10$ mrad, doubling the passbands gives $-0.1181$ and $+0.1795$, respectively. This comparison changes the detected photon number.

For a fixed additional detection efficiency $\epsilon$ common to both arms, the mean and the shot term scale as $\epsilon$, while the excess variances and the covariance scale as $\epsilon^2$. Thus
\begin{align}
 \sigma_N(\epsilon)&=1-\epsilon+\epsilon\sigma_N(1),\\
 \Delta\sigma_N(\epsilon)&=\epsilon\Delta\sigma_N(1),\qquad
 R(\epsilon)=R(1).
\end{align}
Here $\epsilon>0$ must be the same in both settings. Low efficiency still reduces the absolute contrast and complicates its estimation. Unequal efficiencies, spatially dependent losses or technical noise require a new evaluation.

Figure~\ref{fig:contrast}(c,d) varies the idler displacement and the efficiency ratio separately. For the nominal 10-mrad test the ordered contrast crosses zero near $-2.86$ and $+3.90$ mrad of idler displacement. At zero displacement the closest efficiency-ratio crossings to unity are $\epsilon_i/\epsilon_s\simeq0.883$ (ordered) and $1.060$ (first Magnus). These separate scans leave simultaneous errors unconstrained.

For the narrow bands we also varied five numerical settings separately, refining the transverse grid, the frequency grid and the detector quadrature, and enlarging each computational window. With both couplings fixed, the 10-mrad contrasts ranged from $-0.08642$ to $-0.08335$ (ordered) and from $+0.09659$ to $+0.09759$ (first Magnus), with endpoints rounded outward. All five tests preserved the signs at all 201 widths. Across both models the largest absolute shifts in $K_q$ were 0.0101 or less before filtering and 0.00041 or less with the 10-mrad masks. These variations measure discretization sensitivity, not statistical errors.

\subsection{Nondegenerate angular anticorrelation}
For configuration B at \(g=4\), the computed occupations are \(N_s=12.1215\) and \(N_i=13.0066\), with angular standard deviations 36.813 and 41.214 mrad. The unequal finite-band counts do not imply a failure of pair creation: these two bands do not exhaust or independently partition all channels of the pulsed type-I field. We do not impose a separately conserved photon number for each chosen band.

\begin{figure*}[tb]\centering
\includegraphics[width=\textwidth]{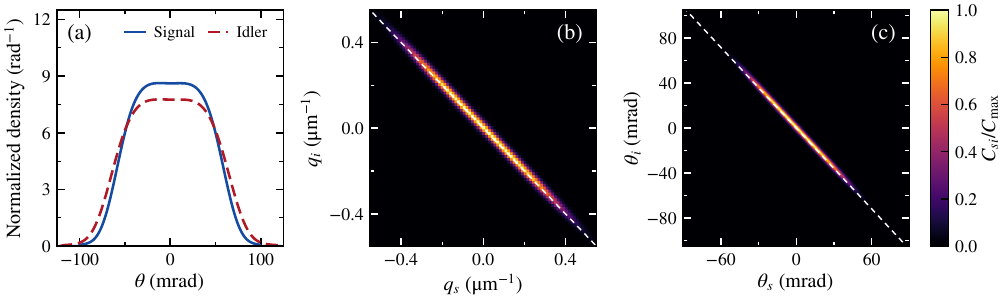}
\caption{Configuration B at \(g=4\). (a) Normalized single-band angular densities. (b) Connected transverse covariance and the guide \(q_i=-q_s\). (c) Connected external-angle covariance and the central-frequency kinematic curve in Eq.~\eqref{eq:ridge}. Each covariance panel is normalized by its own maximum. The displayed regions are cropped for visibility; occupations and reported regression statistics use the full saved numerical domains.}
\label{fig:long}\end{figure*}

Figure~\ref{fig:long} shows the single-band profiles and the connected covariance. A narrow-pump-angular-spectrum limit favors \(q_s+q_i\simeq0\). Equation~\eqref{eq:air} then gives
\begin{equation}
 \sin\theta_i\simeq-\frac{\omega_s}{\omega_i}\sin\theta_s,
 \qquad \frac{\dd\theta_i}{\dd\theta_s}\bigg|_{0}
 \simeq-\frac{1.09}{0.91}=-1.197802 .
 \label{eq:ridge}
\end{equation}
This is a kinematic expectation, not a new gain-induced law. The central-frequency curve is overlaid on the full band-integrated result; finite bandwidth and pump momentum width need not follow it exactly.

To quantify the map geometry, normalize its nonnegative values as
\begin{equation}
 \mathcal P_C(\theta_s,\theta_i)
 =\frac{C_{si}(\theta_s,\theta_i)}{\int C_{si}(\theta_s,\theta_i)\dd\theta_s\dd\theta_i}.
\end{equation}
The covariance-weighted least-squares slope and shape correlation are
\begin{equation}
 m_C=\frac{\avg{\delta\theta_s\delta\theta_i}_C}{\avg{\delta\theta_s^2}_C},\qquad
 r_C=\frac{\avg{\delta\theta_s\delta\theta_i}_C}
 {\sqrt{\avg{\delta\theta_s^2}_C\avg{\delta\theta_i^2}_C}}.
\end{equation}
We obtain \(m_C=-1.194509\) and \(r_C=-0.996368\) for B. The slope differs from the central-frequency small-angle estimate by about 0.275\%. Configuration A at \(g=4\) has \(m_C=-1.124075\) and \(r_C=-0.940116\); its covariance is less concentrated around an ideal anticorrelation line. The two configurations change both crystal length and pump width, so their comparison does not isolate a length dependence. Furthermore, \(r_C\) is a geometrical statistic of a covariance map, not a measured noise-reduction factor or an entanglement witness.

\subsection{Application: matching finite angular collection regions}
The calculated covariance can be contracted with a specified optical acceptance to predict a directly measurable quantity. Let \(A_a(\theta)\in[0,1]\) be an angular \emph{intensity} transmission, applied after the spectral band \(B_a\). For independent passive collection in the two disjoint channels,
\begin{align}
 \mathcal C_A(\mu_i)
 &=\avg{\Delta\hat N_{s,A}\Delta\hat N_{i,A}}\notag\\
 &=\int\dd\theta_s\dd\theta_i\,
 A_s(\theta_s)A_i(\theta_i;\mu_i)C_{si}(\theta_s,\theta_i).
 \label{eq:collected}
\end{align}
Here \(\hat N_{a,A}\) is the transmitted photon number. Independent loss introduces no additional inter-arm shot-noise term in this cross covariance. The response is taken to act identically at a given external angle within each band; a coherent projection onto a single spatial mode would require field-amplitude information and is a different measurement.

For configuration B we use Eq.~\eqref{eq:acceptance} with \(\mu_s=30\) mrad and equal response widths \(a=3\) mrad. These are unit-peak intensity transmissions, not normalized probability densities. We scan \(\mu_i\) using configuration B at \(g=4\), without repeating propagation. The primary contraction is performed on the frequency-resolved canonical covariance at each mode's physical external angle; no interpolation of the displayed covariance image is needed.

\begin{figure*}[t]\centering
\includegraphics[width=\textwidth]{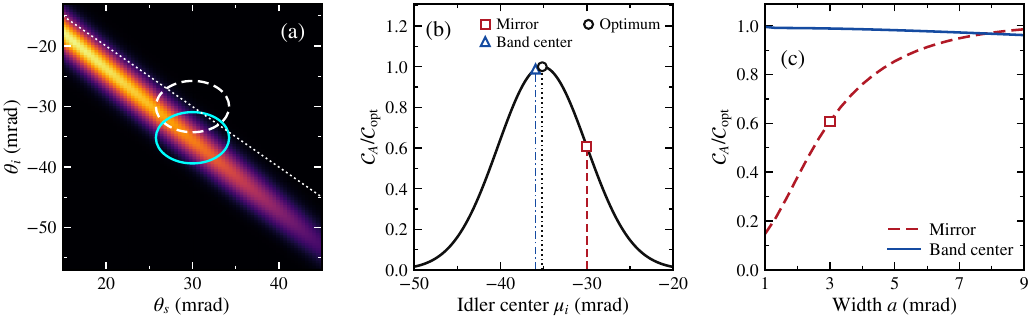}
\caption{Collection-angle matching calculated from configuration B at \(g=4\). (a) Detail of the band-integrated angular covariance, normalized by its maximum. White dashed and cyan contours show \(A_sA_i=e^{-1}\) for the mirror and optimized collection settings at \(a=3\) mrad. (b) Idler-center scan at fixed \(\mu_s=30\) mrad. The mirror setting collects 60.81\% of the optimized cross covariance; the band-center guide collects 98.86\%. (c) Dependence on the Gaussian intensity-response width, with each width normalized by its own best idler center. Curves in (b,c) use frequency-resolved canonical contractions, not the interpolated display in (a).}
\label{fig:collection}\end{figure*}

Figure~\ref{fig:collection} gives the resulting alignment curve. Its maximum occurs at \(\mu_i=-35.155\) mrad. Setting the idler to the degenerate mirror angle, \(-30\) mrad, retains only \(0.6081\) of this maximum. Thus, in this specified example, mirror alignment misses 39.2\% of the attainable \emph{cross covariance}. The central-frequency kinematic setting, \(-35.936\) mrad, retains \(0.9886\). The small difference between this guide and the optimum is determined by the finite-band covariance and the collection weights. It cannot be assigned to walk-off or gain alone without additional controlled comparisons.

The result also depends on acceptance width. Figure~\ref{fig:collection}(c) repeats the scan for \(a=1\)--9 mrad and normalizes each case by its own optimum. Narrow angular acceptance is particularly sensitive to registration. At broader acceptance the mirror setting becomes less restrictive, while the optimum can shift because a different part of the emission is collected. None of these normalized curves is a fraction of photon pairs or a noise-reduction factor.

All seven existing independent B refinements were reprocessed for the \(a=3\)-mrad example. The largest relative change in the optimized covariance is 0.804\%, the mirror-to-optimum ratio changes by at most 0.082\%, and the optimal center shifts by less than 0.005 mrad. These checks establish the resolution of this detector-response example, in addition to the previously defined global convergence norms. A contraction of the mapped angular density agrees with the direct canonical value to a relative difference of \(9.4\times10^{-5}\).

\subsection{Convergence and coordinate-mapping sensitivity}
All six prescribed checks for A and all seven checks for B pass at \(g=4\). The lower-gain points use the same production grids; a separate refinement series at each lower gain is not reported. Table~\ref{tab:convergence} gives the individual B results. The largest occupation, spatial-density, angular-shape, and spatial-covariance changes are 0.3761\%, 0.6008\%, 0.4173\%, and 0.8312\%, respectively. In A, the largest occupation and spatial-covariance changes are 0.5796\% and 1.2550\%. These comparisons are performed against each configuration's own baseline; convergence of A is not used as evidence for B.

\begin{table*}[tb]\centering\small
\caption{Configuration B: independent relative changes against the production baseline. Values are percentages. Counts, density, and angular-shape columns report the larger change of the two detector arms. Acceptance thresholds are 1\%, 1\%, 1\%, and 3\%, respectively.}
\label{tab:convergence}
\begin{tabular}{lrrrr}\toprule
Check & Counts (\%) & Density (\%) & Angle shape (\%) & Covariance (\%) \\
\midrule
Spatial grid & 0.0003 & 0.0282 & 0.0239 & 0.3890 \\
Spatial window & 0.2384 & 0.1033 & 0.4173 & 0.0219 \\
Frequency grid & 0.3761 & 0.6008 & 0.3994 & 0.8312 \\
Frequency window & $<10^{-4}$ & $<10^{-4}$ & $<10^{-4}$ & $<10^{-4}$ \\
ODE tolerance & $<10^{-4}$ & $<10^{-4}$ & $<10^{-4}$ & $<10^{-4}$ \\
Detector rule & 0.0259 & 0.0658 & 0.0587 & 0.1921 \\
Pump diffraction & 0.0157 & 0.0169 & 0.0136 & 0.0392 \\
\bottomrule
\end{tabular}\end{table*}

\begin{figure*}[tb]\centering
\includegraphics[width=.90\textwidth]{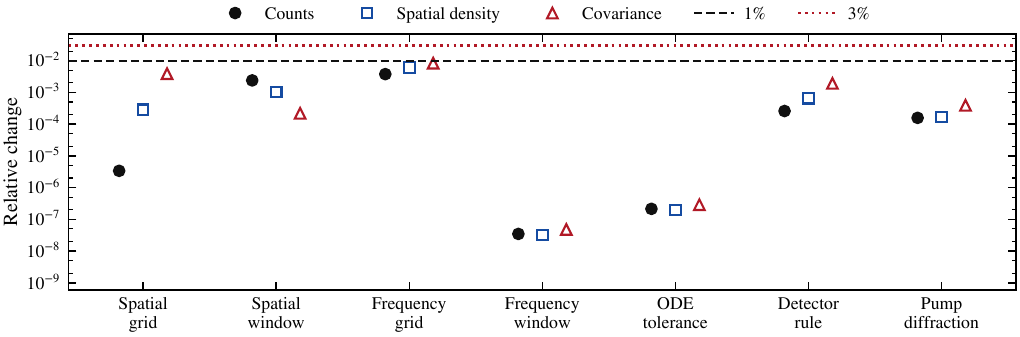}
\caption{Configuration B convergence comparisons on a logarithmic scale. Symbols are offset horizontally for clarity. Counts and spatial densities are compared against the 1\% threshold, while covariance is compared against 3\%. Changes below \(10^{-9}\) are plotted at \(10^{-9}\) only for visibility. The underlying numerical values are retained in the data.}
\label{fig:convergence}\end{figure*}

For B, the absolute canonical residual at the baseline is \(1.51\times10^{-7}\), and its largest value over all eight calculations is \(2.50\times10^{-7}\). Integrating the external angular density reproduces the direct canonical counts to relative differences of \(6.74\times10^{-5}\) and \(5.12\times10^{-5}\) in the baseline. These diagnostics complement grid convergence rather than replace it.

Mapping a narrow covariance ridge is itself numerically consequential. Applying linear and cubic coordinate maps to \emph{identical} B propagation data changes the physical-\(q\) covariance by 8.505\% in relative \(L^2\) norm, although the corresponding signal single-band density changes by only 0.0194\%. A separate analytic Gaussian covariance test gives a cubic-mapping relative error of 0.0500\% and a cubic-to-linear error ratio of 0.0145. The production cubic map is then independently checked by transverse-grid refinement, which changes the covariance by 0.3890\%. The 8.505\% comparison is a reconstruction sensitivity, not a physical effect or an error estimate for the final converged solution.

Detector quadrature is similarly tested independently. For B, changing two to three Gauss nodes per band changes the spatial covariance by 3.428\%, failing the prescribed 3\% criterion. Three nodes are therefore used in the final baseline, with the three-to-four-node comparison giving 0.1921\%. This distinction prevents apparently smooth single-band intensities from concealing an unresolved two-band correlation ridge.

\section{Discussion and scope}
The benchmark connects three operations that should be kept explicit: frequency-coupled propagation, selection of finite output bands, and frequency-dependent conversion to external angles. Restricting the interaction to the detected pair of frequencies would solve a different problem. Likewise, using one central-frequency angular Jacobian throughout a finite band would change the measured density and covariance. Our implementation keeps these operations separate and tests the detected observables under enlarged intermediate windows. Spatial observables here describe transverse momentum and far-field emission angles; a near-field position-space reconstruction is not included.

\subsection{A measurement with a fixed pump}
For configuration A, separate the two bands of Eq.~\eqref{eq:bands} and form their far fields. With $f_s=f_i=100$ mm the paraxial mask centers are $+3.00$ and $-3.59$ mm, with 1.00 mm rms intensity widths for the 10-mrad test. Alternate between full collection and the pair of unit-peak masks at fixed pump settings. Record both counts on each pulse, calibrate the two gains against a shot-noise reference and estimate Eq.~\eqref{eq:nrf} separately in each setting. A confidence interval for the difference can be obtained by resampling acquisition blocks while keeping the two arms paired. Measure the angular transfer function of the open reference as well as that of the masks. A finite reference aperture should enter the same contractions as any other loss.

The measured sign tests the two predictions only if the actual operating point is constrained. The two-dimensional collection, spectral transmission, arm imbalance and pump calibration must be independently characterized before comparing a specific apparatus with this one-dimensional benchmark. A throughput change is expected: in the ordered example the masks transmit only 15.9\% of the signal. A lower noise factor alone does not establish better precision at fixed incident flux.

\subsection{Detector registration and correlation imaging}
The collection example makes the experimental output of the model explicit: a predicted covariance map can be used to choose paired detector regions for specified spectral passbands. In a paraxial Fourier plane, the coordinate \(X_a\simeq f_a\theta_a\) obeys the band-center guide
\begin{equation}
 X_i\simeq-\frac{f_i}{f_s}\frac{\omega_s}{\omega_i}X_s .
 \label{eq:pixel}
\end{equation}
For equal effective focal lengths, the nondegenerate images require a relative scale as well as a reflection. In the ideal band-center limit, choosing \(f_i/f_s=\omega_i/\omega_s\) compensates this scale; calibrated pixel registration can implement the same operation numerically. A finite-band ridge generally also has a width and nonuniform weighting, so a single scale factor need not provide the best collection everywhere.

This is relevant to intensity-correlation imaging and absorption measurements, where the reference pixels should collect fluctuations correlated with those illuminating the sample~\cite{Brida2010,Samantaray2017}. The present model predicts the source-side spectral and angular registration before a sample. Transmission, aberrations, detector efficiency, and pixel response can subsequently be included in the measurement functions. The one-transverse-dimensional calculation describes a line of such detector regions; a full image requires two transverse dimensions.

\subsection{Connection to reference-assisted intensity sensing}
For fixed collected modes, a weighted reference count can be used to subtract correlated fluctuations. The variance of the difference is
\begin{align}
 \operatorname{Var}(\hat N_{s,A}-\beta\hat N_{i,A})
 &=\operatorname{Var}(\hat N_{s,A})
 +\beta^2\operatorname{Var}(\hat N_{i,A})\notag\\
 &\quad-2\beta\mathcal C_A .
 \label{eq:reference}
\end{align}
Thus \(\mathcal C_A\) is one of the quantities entering the noise budget of an intensity measurement. For a given pair of collected modes with nonzero idler variance, the minimum over the electronic weight occurs at \(\beta=\mathcal C_A/\operatorname{Var}(\hat N_{i,A})\). Collecting the correlated reference region is consequently a practical prerequisite for exploiting the source.

Maximizing \(\mathcal C_A\) alone is not equivalent to minimizing measurement noise when the aperture is varied: the individual variances and mean counts also change. The 500-\(\mu\mathrm{m}\) alignment example optimizes the collected cross covariance. The independent 100-\(\mu\mathrm{m}\) ordering comparison additionally computes both auto variances and a source-side sub-shot-noise criterion. It does not yet include a sample response, technical detector noise, or a fixed-dose estimator. Phase-sensitive interferometry would further require the relevant quadrature modes and phase information. For equal, mode-independent detection efficiency \(\eta_d\) in the two arms and no added noise, Eq.~\eqref{eq:noisecontractions} gives \(\sigma_N(\eta_d)=1-\eta_d+\eta_d\sigma_N(1)\); at \(\eta_d=0.8\), the brightness-matched predictions become 0.9062 (ordered) and 0.7397 (first Magnus). This is an explicit loss model, not an efficiency measurement.

\subsection{Model scope and further extensions}

The results support nonlinear enhancement of the finite-band occupation, unequal external angular widths, and a well-resolved nondegenerate angular anticorrelation ridge. The ordering comparison goes further by calculating the source-side noise reduction of the specified detected bands. It does not establish gain-induced spectral splitting of an initially degenerate unfiltered spectrum. That phenomenon, studied for a dispersive type-II waveguide in Ref.~\cite{Taheri2026}, requires different polarization dynamics and a different diagnostic. The one-pair Schmidt analysis applies only in the weak-gain limit. The finite-gain noise calculations do not determine a full squeezing spectrum, entanglement dimensionality, or the sensitivity of a complete sensing apparatus.

Several physical extensions remain: two transverse dimensions, polarization-resolved propagation, frequency-dependent walk-off and coupling prefactors, interfaces and optical collection losses, and pump depletion. The reference coupling \(g\) has no calibrated mapping to experimental pulse energy; comparing A and B at the same \(g\) is a comparison in this kernel normalization, not a same-power experiment. The fixed 20-fs pulse and finite gain sample do not define universal scaling laws. Finally, the current convergence claim concerns the two specified detector bands, not the complete unfiltered emission spectrum or an infinite computational domain.

\section{Conclusion}
The number of occupied transverse coherence modes and the noise of a photon-number difference answer distinct questions. In a pulsed type-I model both longitudinally ordered propagation and the first Magnus exponential predict fewer collected spatial modes under the same angular filtering. After calibrating the latter to the full-angle signal brightness, they predict opposite changes in noise. The covariance excess in Eq.~\eqref{eq:budget} accounts for this difference. The sign provides a two-setting test insensitive to fixed common attenuation, with sensitivity to alignment and arm imbalance that can be quantified before measurement. The separate long-crystal example shows how nondegenerate angular registration affects the collected covariance. Both predictions refer to specified finite bands, detector functions and a scalar undepleted-pump model.

\begin{acknowledgments}
The author acknowledges the use of OpenAI's ChatGPT 6.3 Astra
for assistance with mathematical derivations, numerical implementation,
data analysis, figure preparation, and manuscript editing.
The author takes full responsibility for the scientific content,
accuracy, and conclusions of this work.
\end{acknowledgments}

\paragraph{Data and code availability.}
The data and code used for the numerical results are available from the author upon reasonable request. These include the canonical moments for the ordering comparison, aperture scans, figure scripts, propagation code, and the model parameters. Spatial modes are reconstructed from the restricted first-order coherence function; they are not inferred from intensity alone. Numerical validation includes dense matrix-exponential evaluation, the constant-kernel ordering limit, and analytic squeezed-state counting with loss. All results in this work are numerical calculations; no experimental measurements were made.

\appendix
\section{Dispersion and normalization conventions}\label{app:material}
The BBO indices use the manufacturer coefficients \cite{Castech}, with vacuum wavelength \(\lambda\) in micrometers:
\begin{align}
 n_o^2(\lambda)&=2.7359+\frac{0.01878}{\lambda^2-0.01822}-0.01354\lambda^2,\\
 n_e^2(\lambda)&=2.3753+\frac{0.01224}{\lambda^2-0.01667}-0.01516\lambda^2,\\
 n_{e,\mathrm{eff}}^{-2}(\lambda,\zeta)&=\frac{\cos^2\zeta}{n_o^2(\lambda)}+\frac{\sin^2\zeta}{n_e^2(\lambda)}.
\end{align}
The implementation restricts all evaluated wavelengths to 0.22--1.06 \(\mu\mathrm{m}\), with no temperature correction. It solves \(k_p(\omega_p)=k_o(\omega_s^*)+k_o(\omega_i^*)\) for the cut, using \(\lambda_s^*=650\) nm and \(1/\lambda_i^*=1/\lambda_p-1/\lambda_s^*\). The walk-off value \(\rho=0.067\) rad is held fixed as a model convention rather than recomputed for every pump spectral component.

All quadrature refinements use the same factor \(\sigma\tau\omega_0/(2\pi)\) in Eq.~\eqref{eq:kernel}. In the explicit monochromatic reference sector, the temporal measure is replaced by a single-frequency normalization and the original spatial kernel is recovered. A one-node temporal reference is therefore a reduction test, not a faithful discretization of the stated finite pulse. In particular, taking a monochromatic limit at fixed finite-pulse normalization without specifying which pump amplitude or energy is held fixed would be ambiguous.

\section{Exact rotation and the pump-diffraction expansion}\label{app:rotation}
Define \(k_r\) and \(p\) as in Eq.~\eqref{eq:p}, and
\begin{align}
 B&=k_p(\omega+\omega')-k_r(\omega)-k_r(\omega'),\\
 G&=p+p'+B\sin\rho,\qquad d=\frac{t}{\cos\rho}-k_r(\omega),\\
 r&=\sqrt{k_p(\omega+\omega')^2-Q^2}-k_p(\omega+\omega').
\end{align}
The spatial envelope and longitudinal phase in Eq.~\eqref{eq:kernel} then obey the exact identity
\begin{multline}
 e^{-\sigma^2(D\sin\rho+Q\cos\rho)^2/2}e^{\ii(D-Q\tan\rho)z}
 \\
 =e^{-\sigma^2(G+r\sin\rho)^2/2}e^{\ii(B+r)z}e^{-\ii(d+d')z}.
\end{multline}
The coordinate Jacobians and the single-particle phases on the right are retained. With \(\ell_1=\ii z-\sigma^2G\sin\rho\), expansion of the remaining factor gives
\begin{align}
 F&=F_0+Q^2F_2+Q^4F_4+O(Q^6),\\
 F_2&=-F_0\frac{\ell_1}{2k_p},\\
 F_4&=F_0\left[-\frac{\ell_1}{8k_p^3}+\frac{\ell_1^2-\sigma^2\sin^2\rho}{8k_p^2}\right].
\end{align}
Here \(F_0\) includes the spectral envelope, the zero-order spatial Gaussian, the \(e^{\ii Bz}\) phase, and the quadrature prefactor. Since \(k_r\) is affine in frequency, \(B\) depends only on the frequency sum, making the uniform-background factors Hankel kernels. Production B uses \(F_0\); the full-grid \(F_0+Q^2F_2\) comparison is the last row of Table~\ref{tab:convergence}. Separate small-grid tests compare these constructions with the unexpanded original kernel. Agreement between two expansion orders is numerical evidence for the sampled regime, not a uniform remainder bound outside it.

\section{Details of the independent convergence comparisons}
For A, the transverse-grid refinement changes 61 to 91 nodes at fixed total cell width, and the transverse-window test uses 91 nodes at unchanged spacing. The background frequency refinement changes \(\Delta\eta=0.01\) to 0.005 at fixed window, and the frequency-window test enlarges \(\pm0.25\) to \(\pm0.33\). The detector rule changes two to three Gauss nodes per band. For B, the transverse refinement changes 145 to 217 nodes at fixed total cell width 1.94 \(\mu\mathrm{m}^{-1}\), while the enlarged transverse window uses 193 nodes at fixed spacing \(1.94/145\). The background frequency refinement halves \(\Delta\eta=0.005\); the enlarged frequency window again uses \(\pm0.33\). The detector rule changes three to four nodes per band. In both configurations the tightened ODE tolerances are \(2\times10^{-8}\) and \(2\times10^{-10}\).

For a tested observable \(f\), a relative \(L^2\) change is evaluated as \(\|f_{\mathrm{test}}-f_{\mathrm{base}}\|_2/\|f_{\mathrm{base}}\|_2\) on a common physical-coordinate domain. Angular shapes are divided by the respective directly summed occupations before comparison; occupations have their own independent test. The absolute canonical diagnostic is the larger elementwise residual of \(UU^\dagger-VV^\dagger-I\) and \(UV^T-(UV^T)^T\) over the selected output rows. Row selection does not discard any input columns in these products.

For numerical reproducibility, propagation uses independent output blocks of 32 rows in B, with internal batches of eight. These are execution parameters: all blocks contribute to the final global normal and anomalous moments. Checkpoints record the physical configuration and tolerances, and independently locked blocks can be prepared in parallel without changing the specified kernel or quadrature. Direct small-grid comparisons test both block assembly and resumed execution. The data records retain enough precision to distinguish a numerical reconstruction error from a change in the underlying propagation.

\bibliography{references}
\end{document}